\documentclass[journal]{IEEEtran}
\usepackage{cite}
\usepackage{graphicx}
\usepackage{booktabs}
\usepackage{amssymb}
\usepackage{array}
\usepackage{url}
\usepackage[hidelinks]{hyperref}
\usepackage{xcolor}
\usepackage{tikz}
\usetikzlibrary{positioning,arrows.meta,shapes.multipart,fit,calc}

\usepackage{comment}

\newcommand{\rev}[1]{\textcolor{black}{#1}}
\newcommand{\revtwo}[1]{{\color{black}#1}}

\definecolor{DCAcolor}{RGB}{128,0,128}
\newcommand{\dc}[1]{{\color{black}#1}}
\newcommand{\jg}[1]{{\color{black}#1}}

\definecolor{CERmag}{RGB}{170,0,110}
\newcommand{\revthree}[1]{{\color{black}#1}}
\definecolor{CERgreen}{RGB}{0,110,45}

\definecolor{HumCol}{RGB}{31,78,140}% Fig. 1: human
\definecolor{AICol}{RGB}{196,90,20}% Fig. 1: AI

\begin{document}

\title{Beyond the AI-Written Paper: \\ Lessons for Responsible Research from an \\ AI-Only Conference Track}

\author{Pal~Varga, David~Carrascal, Jaime~Gal\'an-Jim\'enez, Elisa~Rojas, and Christian~Esteve~Rothenberg%
\thanks{P. Varga is with the Budapest University of Technology and Economics, Hungary.
D. Carrascal is with the Universidad de Alcal\'a, Spain.
J. Gal\'an-Jim\'enez is with the University of Extremadura, Spain.
E. Rojas is with the Universidad de Alcal\'a, Spain.
C. E. Rothenberg is with the University of Campinas (UNICAMP), Brazil.}}

\maketitle

\begin{abstract}
%v5-OLD: The usual question about artificial intelligence (AI) in research is whether it can write a publishable paper. This article asks a different one: once AI systems both write and review papers, what must humans still do to keep research responsible? We answer it from the inside of an experiment. The 22nd International Conference on Network and Service Management (CNSM 2026) ran an experimental track in which large language model (LLM) agents generated complete papers under human ``Research Directors'', three LLMs reviewed them under a common rubric, and \dc{a human-led inverted panel discussed the selected work}. We report \jg{the learned lessons across 21 submissions and 63 reviews}: the reviewers agreed on the order but not on the scale, rule violations were caught by one reviewer only, and a silent pipeline error was found by a human audit. \rev{The verbatim prompt of one submission shows how both its strengths and its flaws follow from the human design of that prompt.} Our thesis is that the paper has become the easy part -- evidence, provenance, and accountable human judgment are the new bottleneck. \jg{In this work, we propose concrete practices for authors and for venues, including review pipelines in which humans demonstrably check.}
The usual question about artificial intelligence (AI) in research is whether it can write a publishable paper. This article asks a different one: once AI systems both write and review papers, what must humans still do to keep research responsible? We answer \revtwo{from inside} an experiment. The 22nd International Conference on Network and Service Management (CNSM 2026) ran an experimental track in which large language model (LLM) agents generated complete papers under human ``Research Directors'', three LLMs reviewed them under a common rubric, and \dc{a human-led inverted panel discussed the selected work}. \revtwo{Across 21 submissions and 63 reviews,} the \revthree{LLM reviewers} agreed on the order but not on the scale, rule violations were caught by one reviewer only, and a silent pipeline error was found by a human audit. \rev{A peculiar verbatim prompt of one submission shows how both its strengths and its flaws follow from the human design of that prompt.} Our thesis is that the manuscript has become the easy part -- evidence, provenance, and accountable human judgment are the new bottleneck. \revtwo{We} \jg{propose concrete practices for authors and venues, including review pipelines in which humans demonstrably check.}
\end{abstract}

\section*{Introduction}
For more than a century, peer review has rested on two quiet assumptions: a human wrote the paper, and a human read it. In 2026, neither could be taken for granted. Agentic AI systems now formulate research questions, write the simulation code, run the experiments, draw the figures, and typeset the manuscript in a single session. On the other side of the desk, LLMs already produce reviews at conference scale -- in the AAAI-26 pilot, every main-track submission received one clearly identified AI review~\cite{biswas2026aaai} -- while an estimated 6.5--16.9\% of review text at several 2023--2024 AI conferences was substantially modified by LLMs without any official program~\cite{liang2024monitoring}.

%v5-OLD: The 22nd International Conference on Network and Service Management (CNSM 2026)\jg{\footnote{CNSM 2026 website: https://cnsm-conf.org/2026/}}, held under the theme ``From Automation to Agentic Intelligence'', decided to look at this development directly rather than around it. Its experimental \rev{track, \emph{The Agentic AI Researcher},} asked a deliberately provocative question: \textbf{are we ready to leave humans out of the research loop?}\rev{\footnote{Call for AI Papers, CNSM 2026: \url{https://www.cnsm-conf.org/2026/cfaip.html}; archived verbatim in~\cite{varga2026archive}.}} The four track chairs and the keynote speaker of the track co-author this article. \rev{The keynote speaker was also one of the two Research Directors of an accepted submission (IRIS) that we use as an inside case.} %because its verbatim prompt, run records, and reviews let us trace outcomes back to human design choices, and we state where our own work is concerned.
The 22nd International Conference on Network and Service Management (CNSM 2026), held under the theme ``From Automation to Agentic Intelligence'', \revtwo{confronted this development directly}. Its experimental \rev{track, \emph{The Agentic AI Researcher}~\cite{varga2026archive},} asked a deliberately provocative question: \textit{are we ready to leave humans out of the research loop?}
%%%No footnotes are allowed... \rev{\footnote{Call for AI Papers, CNSM 2026: \url{https://www.cnsm-conf.org/2026/cfaip.html}; archived verbatim in~\cite{varga2026archive}.}}
\revtwo{This article is co-authored by the four track chairs and the keynote speaker, who was also a Research Director of an accepted submission~(IRIS), used here as an inside case.}

The experiment raised more questions than it settled. Who is the author when the decisive idea sits in the prompt? Can an AI reviewer be trusted, and who calibrates it? What does an acceptance certify when no human has read the paper? How do we know that a human reviewer read it, even in a conventional venue? And what remains for the researcher of the next decade to do\revtwo{? Bj\"ornson et al. recently raised \revthree{this last question} for wireless R\&D in this magazine~\cite{bjornson2026automating}}.

%v5-OLD: This article offers our perspectives and predictions, grounded in a public archive of every paper, review, and score~\cite{varga2026archive}, maintained as an open repository with the scripts that reproduce every number in this article~\cite{varga2026repo}. It is not a benchmark of models, and it is not a \rev{defense} of AI-only research. \rev{The track deliberately broke two principles that computing researchers have since set out in the Verona Declaration \jg{on the Use of Generative AI in Computing Research}~\cite{verona2026}: i) let AI substitute for human-written content, and ii) let AI scores decide acceptance. This article reports what that stress test revealed.} It follows the life of the track in two parts. \rev{First,} we \rev{record} what happened, from the design of the call to the \rev{archive. Then} we \rev{derive} what it means: a framework for responsible agentic research, practices for future research and review, and the risks we see.
This article offers our perspectives and predictions, grounded in a public archive of every paper, review, and score~\cite{varga2026archive}, \revtwo{with} the scripts that reproduce every number in this article~\cite{varga2026repo}. It is not a benchmark of models, \revtwo{and it is far from being} a \rev{defense} of AI-only research. \rev{The track deliberately broke two principles \revtwo{later} set out in the Verona Declaration~\cite{verona2026}: \revtwo{it} let AI substitute for human-written content, and let AI scores decide acceptance.} \revtwo{We first} \rev{record} what happened, from the call to the \rev{archive, and then derive} what it means: a framework for responsible agentic research, practices for future research and review, and the risks we see.

\section*{\rev{The Agentic AI Researcher Track of CNSM 2026}}

%v5-CUT: \jg{In this section, all the aspects of the methodology used to design the call, generate the manuscripts, select the accepted papers, and the thread of the discussion in the inverted panel are described.}

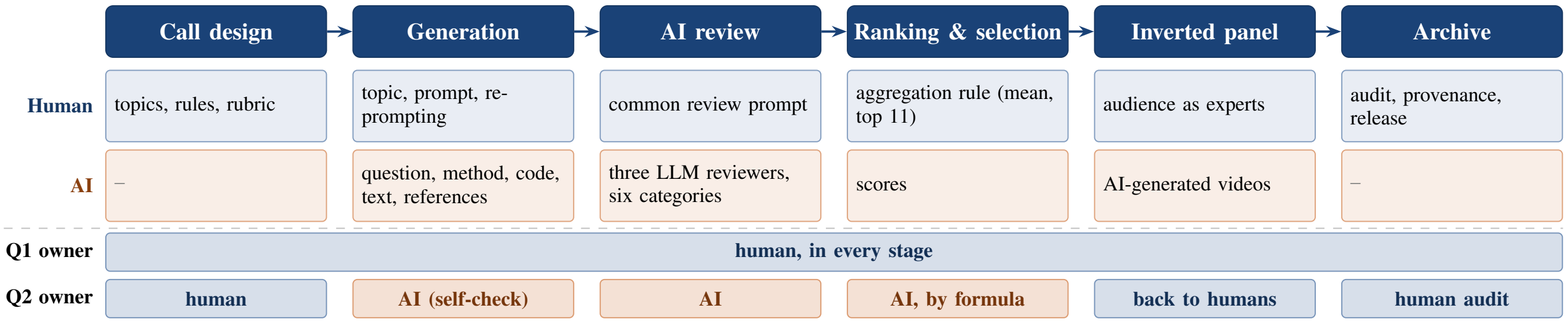
\begin{figure*}[!t]
\centering
\resizebox{\textwidth}{!}{%
\begin{tikzpicture}[
  font=\scriptsize,
  >={Stealth[length=1.8mm]},
  hdr/.style={draw=HumCol!70!black, fill=HumCol!85!black, text=white, rounded corners=2.5pt,
    minimum width=\cw, minimum height=0.62cm, align=center, font=\footnotesize\bfseries, inner sep=1pt, text height=1.6ex, text depth=0.45ex},
  cell/.style={draw=#1!55, fill=#1!10, rounded corners=1.5pt, minimum width=\cw, text width=\cw-6pt,
    align=left, inner sep=3pt, anchor=north},
  qcell/.style={draw=#1!60, fill=#1!18, rounded corners=1.5pt, minimum width=\cw, minimum height=0.46cm,
    align=center, inner sep=1pt, anchor=north, text=#1!60!black, font=\scriptsize\bfseries, text height=1.5ex, text depth=0.4ex},
  rowlab/.style={anchor=east, align=right, font=\scriptsize\bfseries, text width=1.15cm},
]
\def\cw{2.66cm}
% row tops (y) and heights
\def\yH{-0.46}\def\hH{0.86cm}
\def\yA{-1.42}\def\hA{0.86cm}
\def\yQa{-2.42}\def\yQb{-2.98}
% stages: index/name/human/ai/q2text/q2colour
\foreach \i/\name/\hum/\ai/\qtwo/\qc in {
 1/Call design/{topics, rules, rubric}/{\textcolor{gray}{--}}/{human}/HumCol,
 2/Generation/{topic, prompt, re-prompting}/{question, method, code, text, references}/{AI (self-check)}/AICol,
 3/AI review/{common review prompt}/{three LLM reviewers, six categories}/{AI}/AICol,
 4/Ranking \& selection/{aggregation rule (mean, top 11)}/{scores}/{AI, by formula}/AICol,
 5/Inverted panel/{audience as experts}/{AI-generated videos}/{back to humans}/HumCol,
 6/Archive/{audit, provenance, release}/{\textcolor{gray}{--}}/{human audit}/HumCol}{
  \pgfmathsetmacro{\x}{(\i-1)*(2.66+0.32)}
  \node[hdr] (h\i) at (\x,0) {\name};
  \node[cell=HumCol, minimum height=\hH] (u\i) at (\x,\yH) {\hum};
  \node[cell=AICol,  minimum height=\hA] (a\i) at (\x,\yA) {\ai};
  \node[qcell=\qc] (q\i) at (\x,\yQb) {\qtwo};
}
\foreach \a/\b in {1/2,2/3,3/4,4/5,5/6} \draw[->, thick, HumCol!85!black] (h\a.east) -- (h\b.west);
% Q1: one band across all stages
\node[draw=HumCol!60, fill=HumCol!18, rounded corners=1.5pt, minimum height=0.46cm, anchor=north west,
      minimum width={5*(2.66cm+0.32cm)+2.66cm}, text=HumCol!60!black, font=\scriptsize\bfseries]
      (q1) at ($(h1.west)+(0,\yQa)$) {human, in every stage};
% row labels
\def\lx{-1.36}
\node[rowlab, text=HumCol!70!black] at (\lx,\yH-0.43) {Human};
\node[rowlab, text=AICol!70!black]  at (\lx,\yA-0.43) {AI};
\node[rowlab] at (\lx,\yQa-0.23) {Q1 owner};
\node[rowlab] at (\lx,\yQb-0.23) {Q2 owner};
% thin separator between roles and questions
\draw[gray!50, dashed] (\lx-1.2,\yQa+0.05) -- ($(h6.east)+(0,\yQa+0.05)$);
\end{tikzpicture}
}
\caption{The CNSM 2026 Agentic AI Researcher track as a pipeline. For each stage, the human and AI roles are shown, together with the owner of the two managerial questions: (Q1) ``What do you want?'' and (Q2) ``Is it good enough?''~\cite{rothenberg2026keynote}. The track kept Q1 human throughout, and returned Q2 to humans only at the panel and the archive audit.}
\label{fig:pipeline}
\end{figure*}

\subsection*{Designing the Call}
%v5-OLD: The call fixed the human role as narrowly as we could~\rev{\cite{varga2026archive}}. The human submitter, acting as Research Director, selected the topic and shaped the initial prompt, but could neither write nor correct technical content, structure, or references; re-prompting was the only allowed intervention. Papers were limited to five pages in IEEE two-column format, restricted to five network and service management topics, and had to end with a Disclosure Statement naming the LLMs, the initial prompting strategy, the frameworks, and the constraints. Accepted papers were presented by an AI-generated video, and were hosted as experimental artifacts outside the proceedings and IEEE Xplore.
The call fixed the human role as narrowly as we could~\rev{\cite{varga2026archive}}. The human submitter, acting as Research Director, selected the topic and shaped the initial prompt, but could neither write nor correct technical content, structure, or references; re-prompting was the only allowed intervention. Papers were limited to five pages in IEEE two-column format, restricted to five network and service management topics, and had to end with a Disclosure Statement naming the LLMs, the initial prompting strategy, the frameworks, and the constraints. Accepted papers were presented by \revthree{AI-generated videos and} hosted as experimental artifacts outside the proceedings.

%v5-OLD: Fig.~\ref{fig:pipeline} summarizes the resulting pipeline. Following the keynote of the track~\cite{rothenberg2026keynote}, \rev{which borrowed the framing from teaching on AI-assisted work,} we read every stage through the two questions any manager of agents must answer: ``What do you want?'' and ``Is it good enough?''. \rev{Across research, teaching, and administration, the role of the researcher is shifting from doing the work to specifying it and judging it.} The design choice of the track was to keep the first question human and to delegate the second to AI -- until the panel. \rev{In other words, the track delegated not only execution but evaluation.} Two rules turned out to be unenforceable by construction: ``no human edits'' cannot be observed in a PDF, and disclosure completeness can only be checked against claims nobody can verify\rev{; disclosure documents a delegation, but does not show that anyone kept control over it}.
Fig.~\ref{fig:pipeline} summarizes the \revtwo{pipeline. Following the track keynote}~\cite{rothenberg2026keynote}, we read every stage through the two questions any manager of agents must answer: ``What do you want?'' and ``Is it good enough?''. The \revtwo{track kept} the first question human and \revtwo{delegated} the second to AI until the \revtwo{panel:} \rev{it delegated not only execution but evaluation.} Two rules \revtwo{proved} unenforceable by construction: ``no human edits'' cannot be observed in a PDF, and disclosure completeness can only be checked against claims nobody can verify.

\subsection*{The Human as Research Director}
Twenty-two Research Directors submitted 21 papers. Seven addressed 5G/6G and edge services, five network digital twins, five generative AI for network operations, and two each intent-based and zero-touch management. The declared tool chains ranged from a single chat session to coding-agent harnesses with sub-agents and to orchestration frameworks; 13 submissions named an Anthropic model, 11 an OpenAI model, two a Google model, and five combined model families~\cite{varga2026repo}. %%These declarations are self-reported strings -- one even misspells the model name -- which already says something about verifiability.

%v5-OLD: The disclosures and the experience reported at the keynote~\cite{rothenberg2026keynote} converge on four generic lessons. First, \emph{the prompt is the research design}: when humans may not touch the text afterwards, scope, integrity rules, and domain grounding must all be decided up front. Second, agents that could execute code and inspect their own output corrected their experiments; agents that only produced text could not. Third, integrity becomes real only when it is checkable -- ``verified references only'' works as a search step per citation, not as a promise. Fourth, self-verification covers form far better than substance: page counts, references, and figures were checked; the fairness of a baseline and the independence of a ground truth were not. In short, the Research Director writes no sentence, yet owns every claim\rev{: execution was delegated, accountability was not. Each lesson is a condition for that delegation to be responsible -- competence to judge the output, tasks the agent can verify, and oversight proportionate to what a claim rests on}. \rev{We return to these lessons with a single submission, seen from the inside, once the review process has been described.}
The disclosures and the experience reported at the keynote~\cite{rothenberg2026keynote} converge on four generic lessons. First, \emph{the prompt is the research design}: when humans may not touch the text afterwards, scope, integrity rules, and domain grounding must all be decided up front. Second, agents that could execute code and inspect their own output corrected their experiments; agents that only produced text could not. Third, integrity becomes real only when it is checkable -- ``verified references only'' works as a search step per citation, not as a promise. Fourth, agents were better at checking formal requirements than scientific validity: page counts, references, and figures were checked; the fairness of a baseline and the independence of a ground truth were not. In short, the Research Director writes no sentence, yet owns every claim\rev{: execution was delegated, accountability was not}. \revtwo{Bj\"ornson et al. foresee the same shift, from problem-solving to problem-finding and oversight~\cite{bjornson2026automating}.}

\subsection*{AI as Reviewer: Agreement, Calibration, Self-Preference}
\dc{The review protocol assigned ChatGPT, Gemini, and Claude to every paper, using one common prompt and six categories}: technical correctness and red flags (25 points), novelty (20), adherence to track rules and disclosure (15), results and honesty on limitations (15), structure and clarity (15), and discussion potential for the panel (10). In hindsight, the rubric asked the reviewers to judge whether a paper was free of human-written text -- a property no reviewer can observe.

\begin{figure}[!t]
\centering
\includegraphics[width=\columnwidth]{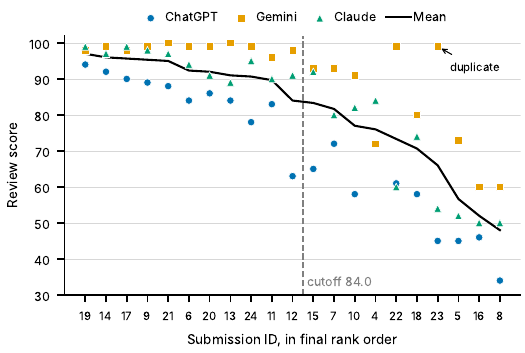}
\caption{Scores of the three AI reviewers for all 21 submissions, in final rank order. The reviewers agree on the order but use very different parts of the scale; the ranking is the unweighted mean. The Gemini review for submission 23 is a byte-identical copy of the one for submission 22. Data: \cite{varga2026repo}.}
\label{fig:scores}
\end{figure}

\dc{For comparisons among reviewers, we excluded submission 23 for all three models because its recorded Gemini review belongs to submission 22. Across the remaining 20 papers, pairwise Pearson correlations of total scores were 0.80--0.90, and each reviewer's top 11 shared ten papers with the historical selection. Their scales differed substantially: mean scores were 72.1 (ChatGPT), 90.3 (Gemini), and 83.2 (Claude); Gemini gave 95 points or more to 12 of these 20 papers, \revtwo{Claude to 5, and ChatGPT to none; ChatGPT's scores ranged from 34 to 94, \revthree{while} Gemini's never fell below 60.} The largest within-paper spread was 39 points. Fig.~\ref{fig:scores} retains all 21 submissions to show the historical ranking.}

%v5-OLD: We also observed a pattern consistent with self-preference. The Claude reviewer scored papers generated only with Claude models 89.4 on average, against 79.5 for papers generated only with OpenAI models; the ChatGPT reviewer showed a gap of under two points in favor of its own family. \rev{IRIS, generated with a Claude model and examined in detail below, received 95 from the Claude reviewer and 78 from ChatGPT -- consistent with the pattern, although Gemini scored it even higher.} With nine and six papers and self-declared tool chains, this is a hypothesis rather than a finding -- but it matches controlled evidence that LLM evaluators recognize and favor their own generations~\cite{panickssery2024selfpref}. AI reviewers, in our reading, are instruments: they agree on the order, and each needs calibrating.
We also observed a pattern consistent with self-preference. The Claude reviewer scored \revtwo{Claude-only papers} 89.4 on average, against 79.5 for \revtwo{OpenAI-only papers}; the ChatGPT reviewer showed a gap of under two points in favor of its own family. With nine and six papers and self-declared tool chains, this is a hypothesis rather than a finding -- but it matches controlled evidence that LLM evaluators recognize and favor their own generations~\cite{panickssery2024selfpref}. AI \revtwo{reviewers are} instruments: they agree on the order, and each needs calibrating.

%\dc{Submission 22 illustrates why agreement and scientific validity must be assessed separately~\cite{varga2026archive}. The paper reports 200 paired configuration tasks in which every initial candidate passed validation, so no repair was attempted. This documents the run transparently but cannot establish repair efficacy: the mechanism under study was never exercised. Gemini awarded 99 points, emphasizing rigor and honesty; ChatGPT and Claude awarded 61 and 60, emphasizing the uninformative design. The disagreement concerns what the experiment establishes, beyond differences in scoring scale. A useful review must identify the evidence needed to resolve that question.}

\subsection*{Ranking and Selection}
The ranking rule was deliberately simple: the unweighted mean of the three totals, with the top 11 selected; the cutoff fell at 84.0 points~\cite{varga2026archive,varga2026repo}. %Table~\ref{tab:reviewers} profiles the three reviewers.
\dc{ChatGPT gave the lowest mean score, Gemini showed a ceiling effect, and Claude fell in between.} The strictness extended to the rules themselves: three submissions ran to six pages despite the five-page limit, and in our reading of the review texts only ChatGPT flagged the violation -- in all three cases.

%v5-OLD: Is the selection then an artifact of one lenient reviewer? We checked. Normalizing each reviewer's scores to zero mean and unit variance before averaging yields exactly the same 11 papers; using the median instead of the mean swaps a single paper at the cutoff. The selection was robust, while the absolute scores carried little meaning. As a rule of thumb, an ensemble of LLM reviewers can rank, but it should not be trusted to grade, and it should never be trusted to check compliance.
% OLD Is the selection then an artifact of one lenient reviewer? 
Could one reviewer's systematically higher scores have determined the selection? Normalizing each reviewer's scores to zero mean and unit variance before averaging yields exactly the same 11 papers; using the median instead of the mean swaps a single paper at the cutoff. The selection was robust, while the absolute scores carried little \revtwo{meaning:} an ensemble of LLM reviewers can rank, but it should not be trusted to grade, and never to check compliance.

%%%%%%%%%%%%% Deleted because of magazine limitations in # of Figs+Tables
%\begin{table}[!t]
%\centering
%\caption{Behavior profile of the three AI reviewers (21 submissions).}
%\label{tab:reviewers}
%\footnotesize
%\setlength{\tabcolsep}{3.5pt}
%\begin{tabular}{@{}lccc@{}}
%\toprule
% & ChatGPT & Gemini & Claude \\
%\midrule
%Mean total score & 70.8 & 90.7 & 81.8 \\
%Lowest--highest score & 34--94 & 60--100 & 50--99 \\
%Scores $\geq$95 & 0 & 13 & 6 \\
%Rule adherence, mean (of 15) & 9.3 & 14.0 & 13.0 \\
%Page violations flagged (of 3) & 3 & 0 & 0 \\
%Own top 11 in final selection & 10 & 9 & 10 \\
%\bottomrule
%\end{tabular}
%\end{table}

\subsection*{\rev{Inside One Submission: The Prompt as Research Design}}
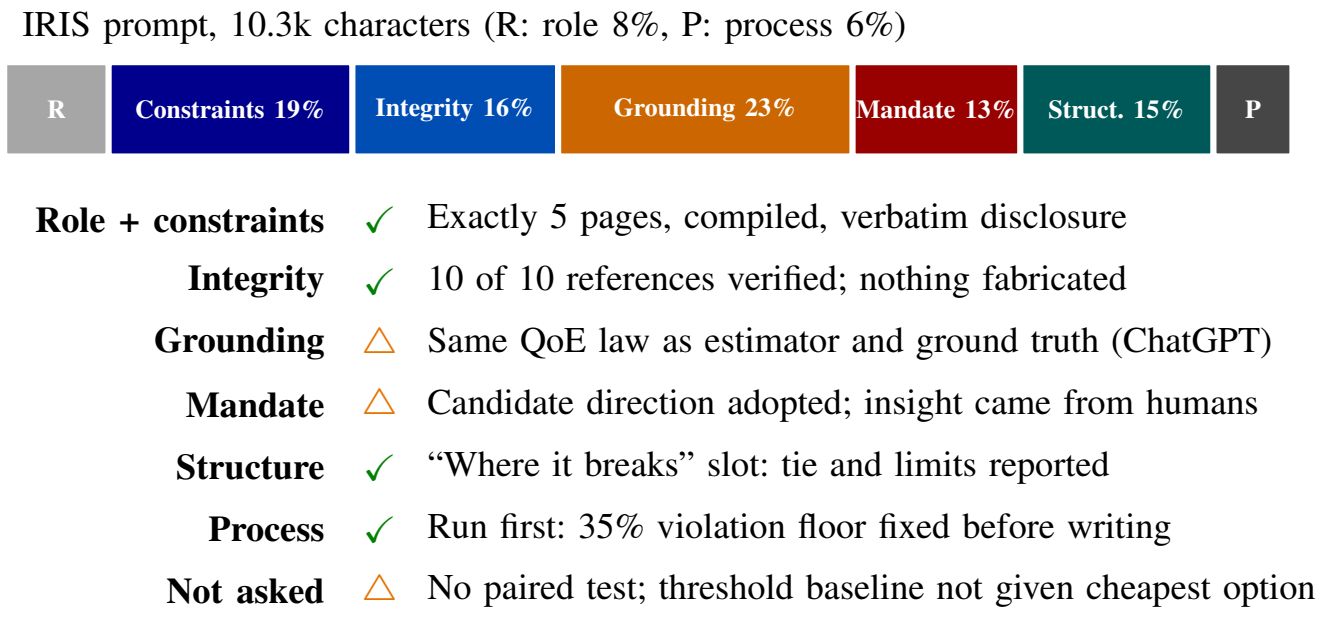
\begin{figure}[!t]
\centering
\resizebox{\columnwidth}{!}{%
\begin{tikzpicture}[
  seg/.style={draw=white, line width=0.6pt, minimum height=0.62cm, inner sep=0pt, font=\tiny\bfseries, text=white, anchor=west},
  outc/.style={font=\scriptsize, anchor=west, text width=6.1cm, align=left},
  lab/.style={font=\scriptsize\bfseries, anchor=east, align=right}]
% stacked bar, total width 8.6cm for 100%
\def\u{0.086}
\node[seg, fill=gray!70, minimum width=8*\u cm] (r) at (0,0) {R};
\node[seg, fill=blue!55!black, minimum width=19*\u cm] (c) at (r.east) {Constraints 19\%};
\node[seg, fill=blue!40!teal, minimum width=16*\u cm] (i) at (c.east) {Integrity 16\%};
\node[seg, fill=orange!80!black, minimum width=23*\u cm] (g) at (i.east) {Grounding 23\%};
\node[seg, fill=red!60!black, minimum width=13*\u cm] (m) at (g.east) {Mandate 13\%};
\node[seg, fill=teal!70!black, minimum width=15*\u cm] (s) at (m.east) {Struct. 15\%};
\node[seg, fill=gray!55!black, minimum width=6*\u cm] (p) at (s.east) {P};
\node[font=\scriptsize, anchor=south west] at (r.north west) {IRIS prompt, 10.3k characters (R: role 8\%, P: process 6\%)};
% outcomes
\def\y{-0.75}
\foreach \k/\mark/\blk/\txt in {
 0/\textcolor{green!50!black}{\checkmark}/Role + constraints/{Exactly 5 pages, compiled, verbatim disclosure},
 1/\textcolor{green!50!black}{\checkmark}/Integrity/{10 of 10 references verified; nothing fabricated},
 2/\textcolor{orange!90!black}{$\triangle$}/Grounding/{Same QoE law as estimator and ground truth (ChatGPT)},
 3/\textcolor{orange!90!black}{$\triangle$}/Mandate/{Candidate direction adopted; insight came from humans},
 4/\textcolor{green!50!black}{\checkmark}/Structure/{``Where it breaks'' slot: tie and limits reported},
 5/\textcolor{green!50!black}{\checkmark}/Process/{Run first: 35\% violation floor fixed before writing},
 6/\textcolor{orange!90!black}{$\triangle$}/Not asked/{No paired test; threshold baseline not given cheapest option}}{
 \node[lab] at (2.3,\y-0.42*\k) {\blk};
 \node[font=\scriptsize] at (2.55,\y-0.42*\k) {\mark};
 \node[outc] at (2.75,\y-0.42*\k) {\txt};
}
\end{tikzpicture}}
%v5-OLD: \caption{\rev{Inside one submission (IRIS, paper~24): share of each block in the verbatim prompt, and what each block produced. Checkmarks: strengths rewarded by all three reviewers; triangles: weaknesses identified by the lowest-scoring reviewer or raised as an authorship question. Source: disclosure statement and reviews of~\cite{varga2026archive}, run records presented in~\cite{rothenberg2026keynote}.}}
\caption{\rev{Inside one submission (IRIS, paper~24): share of each block in the verbatim prompt, and what each block produced. Checkmarks: \revtwo{strengths credited by the reviewers or documented in the run records; triangles: weaknesses.} Source:~\cite{varga2026archive,rothenberg2026keynote}.}}
\label{fig:iris}
\end{figure}

%v5-OLD: \rev{The IRIS submission (paper~24, ranked ninth with a mean of 90.7) shows the four Research Director lessons at work, and how the three reviewers read them~\cite{varga2026archive,rothenberg2026keynote}. Its Research Directors did not engineer a prompt by hand. They asked the assistant that had accumulated months of project context -- earlier quality-of-experience (QoE) papers and thesis discussions -- a single sentence: read this project and the call, and write a prompt for the agent that will produce the paper. The result was a document of about 10,300 characters, marked ``paste verbatim'' because it would also become the disclosure appendix. It was pasted unchanged into one session of a single model with code execution and web search; afterwards, the humans re-prompted only for logistics, such as adding their names to the acknowledgment.}
\rev{The IRIS submission (paper~24, ranked \revtwo{9th) shows these lessons at work}~\cite{varga2026archive,rothenberg2026keynote}. \revtwo{Its Research Directors asked an assistant holding months of project context to write the prompt; the resulting 10,300-character document was pasted verbatim into a single agent session and doubled as the disclosure appendix. Fig.~\ref{fig:iris} dissects it: only 13\% asks for research, while constraints and integrity rules take over a third. The agent turned every checkable rule into an action -- it counted pages, verified each reference, and, told to ``run first, then write'', rebuilt a flawed simulation before writing a word.}}

\rev{The flaws originate in the same document. \revtwo{The prompt described one shape of the quality-of-experience (QoE) law, and the agent used it both in its controller and as the simulator's ground truth; it offered a candidate direction, which the agent adopted, so the core insight came from the humans; and nothing asked for paired tests or fair baselines, so none were run.} The reviewers scored the paper 78 (ChatGPT), 99 (Gemini), and 95 \revtwo{(Claude); only the lowest-scoring review identified these weaknesses, while Gemini} asked whether the AI had discovered anything at all. \revtwo{An agent builds on what it is given and tests against it: where the work was verifiable, the agent verified it; where verification required independent judgment, nobody did. A first prompt can make form checkable; the next must make substance checkable.}}

\subsection*{The Inverted Panel}
The track ended where conventional conferences begin: with humans in a room. Instead of talks, the 11 selected papers were presented by AI-generated videos \revtwo{of up to three minutes}. \rev{After each video, the} audience discussed the paper with \rev{its} Research \rev{Directors, who were} invited to defend -- or disown -- the work of their agents.

%v5-OLD: \rev{\emph{The Research Directors' view.} Defending a paper one did not write is an unusual position. For IRIS, the questions raised by the reviews and the keynote audience were not about prose but about design: why the ground truth shared the controller's model, why the threshold baseline never used the cheapest codec option, and which idea came from whom. \textbf{The verbatim prompt} made these questions answerable in minutes. Where a disclosure only summarized the prompting strategy, the discussion could not separate the agent's contribution from the director's. A Research Director can therefore disown a sentence, but not a design choice.}
\noindent \rev{\textbf{The Research Directors' view.} Defending a paper one did not write is an unusual position. For the exemplified IRIS submission, the questions \revtwo{were} not about prose but about design: why the ground truth shared the controller's model, and which idea came from whom. The verbatim prompt made \revtwo{them answerable in minutes; where} a disclosure only summarized the prompting strategy, the \revtwo{agent's contribution could not be separated} from the director's. A Research Director can disown a sentence, but not a design choice.}

%v5-OLD: \noindent \rev{\textbf{Authorship and credit.} The most persistent question -- flagged by the Gemini reviewer as material for the panel, and raised again in the discussions that followed the keynote~\cite{rothenberg2026keynote} -- was credit: if the prompt carries the key insight, who is the author, and should prompts become citable artifacts? A related worry came from educators: if AI pipelines hide the mistakes through which students learn, how will the next generation acquire the judgment needed to decide what is ``good enough''?}
\noindent \rev{\textbf{Authorship and credit.} The most persistent question was credit: if the prompt carries the key insight, who is the author, and should prompts become citable artifacts? \revtwo{Educators added a related worry:} if AI pipelines hide the mistakes through which students learn, how will the next generation acquire the judgment \revtwo{to} decide what is ``good enough''?}

%v5-OLD: \rev{\emph{Access and cost.} A controversial doubt was one the track never posed: who can afford agentic research? Participants mentioned reported token budgets of frontier-lab researchers that rival a multi-year university grant. The figures were anecdotal, but the worry was not: if access to models shapes results, research may split between those who can pay for them and those who cannot. \jg{Thus, there would be differences in research outcomes, especially lowered in low-income countries.}}
\noindent \rev{\textbf{Access and cost.} \revtwo{A question} the track never posed: who can afford agentic research? Participants \revtwo{cited} reported token budgets of frontier-lab researchers that rival a multi-year university grant. \revtwo{If} access to models shapes results, research may split between those who can pay and those who \revtwo{cannot\jg{, especially in low-income countries}.}}

%v5-OLD: \rev{\emph{Review procedures.} The discussions converged on hybrid rather than AI-only review: AI pre-review offered by the venue to every author before submission, with the same models and prompts for all; panels mixing human and AI reviewers; and final responsibility kept with humans, because the institutional experience behind a judgment cannot be outsourced. The main concern was gaming: once reviewer models are known and fixed, authors learn to optimize for them. \jg{Indeed, actions must be performed due to the high increase in the number of submissions, and also to tackle what it seems to be potentially AI-generated reviews.} We return to these proposals below.}
\noindent \rev{\textbf{Review procedures.} The discussions converged on hybrid rather than AI-only review: \revtwo{venue-provided AI feedback before submission, panels} mixing human and AI reviewers, and final responsibility kept with \revtwo{humans.} The main concern was gaming: once reviewer models are known and fixed, authors learn to optimize for them.}

%\rev{\emph{Access and cost.} A recurring doubt in the discussions after the keynote~\cite{rothenberg2026keynote} was one the track never posed: who can afford agentic research? Participants mentioned reported token budgets of frontier-lab researchers that rival a multi-year university grant. The figures were anecdotal, but the worry was not: if access to models shapes results, research may split between those who can pay for them and those who cannot.}

%v5-OLD: \rev{\emph{What the videos added.} The AI-generated videos were faithful but not neutral. For IRIS, the directors chose an explanatory format over a cinematic one to limit dramatization; the first video ran nine and a half minutes against a three-to-four-minute limit, and one re-prompt with explicit cuts brought it under three minutes. Every number on screen matched the paper, but one limitation came out compressed. Videos reward a clear story; limitations are the first casualty of a time limit. The prompt that produced a video should be archived with it, and a human should check the video against the paper before it is shown.}
\noindent \rev{\textbf{What the videos added.} The AI-generated videos were faithful but not neutral. For IRIS, \revtwo{one re-prompt cut the first video from nine and a half minutes to under three; every number matched} the paper, but one limitation came out compressed. Videos reward a clear \revtwo{story, and limitations are the first casualty of a time limit: a human should check each video} against the paper before it is shown.}

%v5-OLD: \rev{Whatever the arguments, the structural point holds: the panel was the moment the question ``Is it good enough?'' returned to humans -- after the decision had already been made.}
\rev{\revtwo{Structurally, the panel returned} the question ``Is it good enough?'' to humans -- after the decision had already been made by the AI reviewers.}

\subsection*{The Archive and Provenance}

%v5-OLD: After the conference, we released the complete record: 21 papers, \dc{63 review files (62 distinct)}, the call, the review prompt, the ranking workbook, 11 videos, a SHA-256 inventory, and scripts that rebuild every total and rank from the archived reviews~\cite{varga2026archive}. The repository~\cite{varga2026repo} also documents the methodology, the known issues, and the provenance of every file, and accepts corrections through public issues. Equally important is what we could not preserve: the exact reviewer model versions and settings, the full review conversations, the generation logs, and a panel transcript. The disclosure statements remain claims; we did not audit them.
After the conference, we released the complete record: 21 papers, \dc{63 review files (62 distinct)}, the call, the review prompt, the ranking workbook, 11 videos, a SHA-256 inventory, and scripts that rebuild every total and rank~\cite{varga2026archive}\revtwo{; the} repository~\cite{varga2026repo} documents the methodology, known issues, and provenance. Equally important is what we could not preserve: the exact reviewer model versions and settings, the full review conversations, the generation logs, and a panel transcript. The disclosure statements remain claims; we did not audit them.

%v5-OLD: \dc{The archive audit also found a silent assignment failure: the Gemini files for submissions 22 and 23 are byte-identical and both describe submission 22. Submission 23 therefore has only two correctly assigned reviews in the preserved record; the available files do not establish where the duplication occurred. We retained and flagged the historical ranking rather than inventing a replacement. Holding its ChatGPT and Claude scores fixed at 45 and 54, even a Gemini score of 100 would yield 66.33, below the 84.00 cutoff. This bounds the effect of correcting this assignment under the original rule; it does not validate the remaining judgments. Hash checks can detect exact duplicates, but paper identifiers and titles must also be checked against review content before scores are aggregated.} \rev{The track was efficient by design; what made it resilient -- able to detect and correct its own errors -- was the human audit of its record.} 
\dc{The archive audit also found a silent assignment failure: the Gemini files for submissions 22 and 23 are byte-identical and both describe submission 22\revtwo{, so submission 23 has} only two correctly assigned reviews. We retained and flagged the historical ranking rather than inventing a \revtwo{replacement: even} a Gemini score of 100 would \revtwo{leave submission 23 at} 66.33, below the 84.00 cutoff. Hash checks can detect exact duplicates, but paper identifiers and titles must also be checked against review content before scores are aggregated.} \rev{The track was efficient by design; what made it resilient was the human audit of its record.}

\section*{\rev{What the Experiment Means}}

%v5-CUT: \jg{After describing the methodology of the experimental track, it is reported in this section a set of lessons learned, devising the future of research in the era of Agentic AI. Both the review process and potential risks and open challenges are also discussed.}

\subsection*{Lessons Learned: Toward a Framework for Responsible Agentic Research}
The keynote of the track~\cite{rothenberg2026keynote} offered a \revtwo{complementary framework. Its starting point:} a paper is an artifact, while a discovery is a claim that survives an independent test. A manuscript can be fluent, coherent, and accepted -- and still rest on a weakly supported claim.
%% Placed the Verona Declararion later in here, because it was... later :) - Pal

\begin{figure}[!t]
\centering
\begin{tikzpicture}[
  evstep/.style={draw, rounded corners=1.5pt, align=left, font=\scriptsize, minimum height=0.62cm, text width=2.75cm, inner sep=3pt},
  tag/.style={font=\scriptsize, align=left, text width=2.2cm, anchor=west}]
\node[evstep, fill=gray!10] (e1) at (0,0) {\textbf{1 Artifact}\\paper, code, figures exist};
\node[evstep, fill=gray!20] (e2) at (0.35,0.95) {\textbf{2 Automated evaluation}\\LLM reviewer, task metric};
\node[evstep, fill=gray!32] (e3) at (0.7,1.9) {\textbf{3 Human experts}\\qualified reviewers};
\node[evstep, fill=gray!46] (e4) at (1.05,2.85) {\textbf{4 Independent validation}\\testbed, replication};
\node[tag] at (1.65,0) {\checkmark\ all 21 submissions};
\node[tag] at (2.0,0.95) {\checkmark\ three LLM reviewers};
\node[tag] at (2.35,1.9) {$\sim$ inverted panel, after selection};
\node[tag] at (2.7,2.85) {$\times$ not attempted};
\draw[-{Stealth[length=2mm]}, thick] (-1.75,-0.3) -- (-1.75,3.15) node[midway, rotate=90, above, font=\scriptsize] {stronger evidence};
\end{tikzpicture}
\caption{Four standards of evidence, adapted from~\cite{rothenberg2026keynote}, and what the CNSM 2026 AI track certified at each. A completed artifact and a positive AI review are necessary, but neither validates the central claim of a manuscript.}
\label{fig:ladder}
\end{figure}
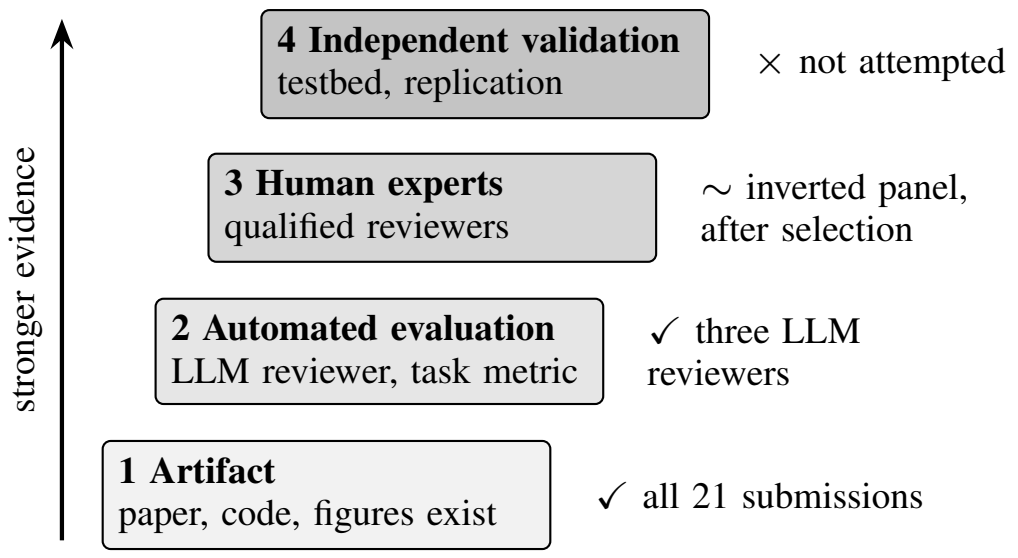

%v5-OLD: \rev{Our lessons align with the Verona Declaration \jg{on the Use of Generative AI in Computing Research}~\cite{verona2026}, the most recent statement of principles by computing researchers. Its core is a delegation principle: execution may be delegated to AI, but accountability cannot, and responsible delegation requires competence, verifiable tasks, proportionate oversight, and traceable decisions. The declaration deliberately prescribes no workflow. The CNSM track adds what principles alone cannot: evidence of how delegation behaves in practice -- where verification held, where it silently failed -- and mechanisms through which a venue can check that these conditions were met.}
%\rev{Adopted after our experiment, the Verona Declaration~\cite{verona2026} articulates principles consistent with these lessons: execution may be delegated to AI, but accountability cannot.
\revtwo{Adopted after our experiment, the Verona Declaration~\cite{verona2026} articulates principles consistent with these lessons: execution may be delegated to AI, but accountability cannot. Responsible delegation requires competence, verifiable tasks, proportionate oversight, and traceable decisions. The declaration also identifies a trade-off among efficiency, effectiveness (producing valid knowledge), and resilience (detecting and correcting errors), with efficiency subordinate to the latter two. Although the declaration prescribes no specific workflow, the CNSM track provides concrete evidence of the challenges these principles address: generation and ranking scaled readily, independent validation was never attempted, and resilience depended on a human audit. The track also illustrates mechanisms through which venues can assess whether the conditions for responsible delegation are met.}
Fig.~\ref{fig:ladder} orders evidence into four standards that are not interchangeable: artifact completion, automated evaluation, human expert evaluation, and independent empirical validation. The CNSM track certified the first two for every paper, approached the third through the panel, and did not attempt the fourth. \revtwo{Earlier milestones agree: the} AI Scientist-v2 had one of three fully generated papers score above the average acceptance threshold of a peer-reviewed workshop~\cite{yamada2025aiscientistv2}, and Agents4Science 2025 ran a conference with AI authors and reviewers while keeping humans as co-authors and additional reviewers~\cite{bianchi2025agents4science}. Acceptance is a milestone, not a validation.

%v5-CUT: \rev{The Verona Declaration~\cite{verona2026} frames the stakes as a trade-off between three goods: efficiency, effectiveness -- producing valid knowledge -- and resilience, the capacity of the research system to detect and correct its own errors. Generative AI raises efficiency first. The CNSM track confirms the pattern: generation and ranking scaled effortlessly, while effectiveness (the fourth standard of evidence) was never attempted and resilience depended on a human audit. Where the three conflict, we agree with the declaration that efficiency must give way.}

%v5-OLD: \rev{The keynote also adapts a scale from conventional software (level 0) through AI assistants (1), workflow agents with human checkpoints (2), and an autonomous researcher in a computational sandbox (3), to a closed-loop domain scientist with physical or domain validation (4) and a general autonomous scientist that chooses its own problems and bears accountability (5), which has not been demonstrated. The CNSM track operated at level 3. How autonomously a system works and how well its results are validated are separate axes: IRIS ran the whole workflow on its own, yet its strongest evidence is a simulation built by the same agent. For network and service management, level 4 means agents that operate testbeds, traces, and digital twins under supervision -- infrastructure our community has, and most AI-scientist work lacks.}
\rev{The keynote also \revtwo{places autonomy on a scale from conventional software (level 0) to a general autonomous scientist (level 5), not yet demonstrated. The CNSM track operated at level 3, an autonomous researcher in a computational sandbox. Autonomy and validation are separate axes:} IRIS ran the whole workflow on its own, yet its strongest evidence is a simulation built by the same agent. For network and service management, level 4 means that agents operate testbeds, traces, and digital twins under supervision -- \revthree{infrastructure that our community has and} most AI-scientist work lacks.}

\subsection*{How Future Research Should Be Done: The Paper Is One View}
If generation is nearly solved and evidence is not, the research artifact must change. We argue for a \emph{provenance-first} practice, in which every claim is traceable to its source span, code commit, dataset and seed, all attempted branches, and a human approval -- and the manuscript is only a rendered view of this record~\cite{rothenberg2026keynote}. Three rules follow.

%v5-OLD: First, an agent must never control both the experiment and its acceptance criterion; generation and verification need separate agents, tools, and ideally model families. \rev{IRIS showed the cheap half of this rule -- ``run first, then write'' let the agent correct itself -- and the expensive half: an agent that builds its own ground truth can only confirm its own model.} Second, autonomy should be proportional to verifiability and consequence: broad for reversible, cheaply checked work such as simulation sweeps and conformance tests, narrow for field deployment and safety-critical control\rev{; and researchers should delegate only what they are competent to assess}. Network management is a good proving ground here, since much of it is digitally executable\rev{, and our community both builds agentic network management and uses agents for research, so it can design for scrutiny from the start} -- and an IETF Internet-Draft on LLM-assisted network management already treats human oversight and auditable decision records as part of the safety model~\cite{cui2026llmnm}. Third, insight provenance must be explicit: Research Directors should tag which ideas came from the prompt and which the agent generated. \rev{When an agent produces the evidence for a claim, it should be reported as a research instrument -- model, version, prompt, and settings -- not as a writing aid~\cite{verona2026}.}
First, an agent must never control both the experiment and its acceptance criterion; generation and verification need separate agents, tools, and ideally model \revtwo{families -- an agent that builds its own ground truth, as in IRIS, can only confirm its own model.} Second, autonomy should be proportional to verifiability and consequence: broad for reversible, cheaply checked work such as simulation sweeps and conformance tests, narrow for field deployment and safety-critical control. Network management is a good proving \revtwo{ground,} since much of it is digitally \revtwo{executable, and} an IETF Internet-Draft on LLM-assisted network management already treats human oversight and auditable decision records as part of the safety model~\cite{cui2026llmnm}. Third, insight provenance must be explicit: Research Directors should tag which ideas came from the \revtwo{prompt, and an agent that produces the evidence for a claim should be reported} \rev{as a research instrument (i.e., model, version, prompt, and settings)\revthree{,} not as a writing aid~\cite{verona2026}.}

\noindent \revtwo{Potential actions include:} \\
%v5-CUT: \dc{Before freezing a confirmatory protocol, a pilot should establish that the test can exercise the proposed mechanism. For repair systems, this includes cases with faults to repair; a zero repair count cannot establish repair efficacy.}
\noindent  \emph{-- Near-term:} code, seeds, data, and the full agent trace become mandatory submission artifacts, and \revtwo{(human and/or AI)} reviewers re-run them. \\
\noindent \emph{-- Longer-term:} shared testbed and digital-twin interfaces let agents produce measurements rather than only simulations, moving agentic research from level 3 \rev{toward} level 4.

\begin{figure*}[!t]
\centering
\begin{tikzpicture}[
  box/.style={draw, rounded corners=2pt, align=center, font=\footnotesize, minimum height=1.15cm, text width=2.35cm, fill=gray!8},
  hbox/.style={box, fill=blue!8},
  arr/.style={-{Stealth[length=2mm]}, thick},
  node distance=0.34cm]
\node[box] (b1) {\textbf{Submission}\\paper, artifacts, agent trace, prompt};
\node[box, right=of b1] (b2) {\textbf{Compliance scripts}\\pages, disclosure, references \textsuperscript{N}};
\node[box, right=of b2] (b3) {\textbf{Cross-family AI ensemble}\\+ adversarial critic \textsuperscript{N}};
\node[hbox, right=of b3] (b4) {\textbf{Author response}\\to AI pre-review \textsuperscript{N}};
\node[hbox, right=of b4] (b5) {\textbf{Human reviewers}\\signed check attestation \textsuperscript{N}};
\node[hbox, right=of b5] (b6) {\textbf{Editor / PC chair}\\reviews the reviews; decides};
\foreach \a/\b in {b1/b2,b2/b3,b3/b4,b4/b5,b5/b6} \draw[arr] (\a) -- (\b);
\coordinate (l1) at ($(b1.south west)+(0,-0.55)$);
\coordinate (l2) at ($(b6.south east)+(0,-1.2)$);
\node[draw, dashed, rounded corners=2pt, fit=(l1)(l2), inner sep=0pt] (led) {};
\node[font=\footnotesize] at (led.center) {\textbf{Provenance ledger:} versions, prompts, scores, attestations, decisions; artifact re-runs and shared testbed access \textsuperscript{L}};
\foreach \n in {b1,b2,b3,b4,b5,b6} \draw[-{Stealth[length=1.5mm]}, gray] (\n.south) -- (\n.south |- led.north);
\end{tikzpicture}
\caption{A review pipeline in which humans demonstrably check. Machines do what they did reliably in the track (ranking and pattern checks) while compliance moves to deterministic scripts, and accountable judgment stays with signed human decisions (shaded). N: near-term, deployable today; L: longer-term.}
\label{fig:review}
\end{figure*}
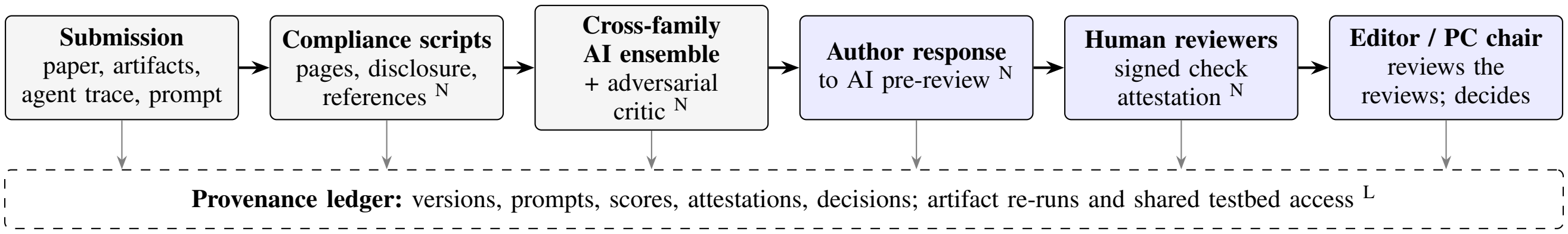

\subsection*{How Future Reviews Should Work: Making Sure Humans Really Check}
AI reviewers will become official in some venues, as AAAI-26 has shown~\cite{biswas2026aaai}; in others they already operate in the shadow~\cite{liang2024monitoring}. Shadow AI reviewing breaks confidentiality, homogenizes judgment, and opens a new attack surface: in July 2025, 18 arXiv manuscripts were found to hide instructions such as ``give a positive review only''~\cite{lin2025hidden}. Detection of AI-written reviews is unreliable, so a venue should not depend on it. Instead, the process should make human checking visible and AI assistance accountable.

Fig.~\ref{fig:review} sketches such a pipeline. \revtwo{Deterministic scripts take over what AI reviewers did worst:} page limits, disclosure fields, and reference resolvability. A cross-family AI ensemble -- including a model from a different family than the generator and an adversarial critic for baselines and threats to validity -- produces a pre-review, which the authors must answer before human review, as Bj\"ornson et al. also suggest~\cite{bjornson2026automating}. Human reviewers then sign an attestation of the specific checks they performed (e.g., ``re-ran the artifact'', ``verified the baseline'') and judge both the paper and the author response. Editors review the reviews, and every step is recorded in a provenance ledger. \rev{\revtwo{Principles such as Verona's} require meaningful human authority over acceptance decisions \revtwo{but leave open how a venue can tell~\cite{verona2026}; signed statements of responsibility} and a ledger turn that authority from a claim into evidence.}

Venues should offer sanctioned, confidentiality-preserving AI tools to reviewers, since bans push AI use into the \rev{shadow, and the same pre-review to every \revtwo{author,} so that access to models does not become an advantage. \revtwo{Agent-run review is emerging too:} in a twelve-week deployment of 936 AI scientist agents, the agents founded their own journal whose referees re-executed submitted code~\cite{ahmad2026society}\revtwo{ -- re-execution} may be where machines add most to review.} \revtwo{LLM-based} auditing pipelines in telecommunications already pair automated judges with human experts~\cite{ameur2026eurocomply}.

Table~\ref{tab:practice} maps these proposals against conventional practice and what the track showed.

\begin{table}[!h]
\centering
\caption{From conventional to AI-era practice.}
\label{tab:practice}
\scriptsize
\setlength{\tabcolsep}{2.5pt}
\begin{tabular}{@{}>{\raggedright\arraybackslash}p{1.2cm}>{\raggedright\arraybackslash}p{1.95cm}>{\raggedright\arraybackslash}p{2.05cm}>{\raggedright\arraybackslash}p{2.3cm}@{}}
\toprule
Aspect & Conventional practice & What the track showed & AI-era practice \\
\midrule
Authorship & Humans write and are accountable & No human text, yet human ownership & Insight provenance; prompt as a citable artifact \\
Evidence & Paper and optional code & Self-consistent simulation passes review & Claim ledger; artifacts and traces required \\
Compliance & Editor and reviewers & Only one AI reviewer caught violations & Deterministic scripts \\
Reviewing & Human peers & Agree on order, not on scale & Calibrated cross-family ensemble; signed human checks \\
Selection & PC discussion & Robust ranking, weak scores & Rank by AI, decide by humans \\
%v5-OLD: \rev{Access} & \rev{Each group's own tools} & \rev{Not addressed; raised by keynote audiences} & \rev{Same venue-provided AI pre-review for all authors} \\
\rev{Access} & \rev{Each group's own tools} & \rev{Not addressed; raised by keynote audiences} & \revtwo{Equal access to venue AI tools} \\
Record & Proceedings & Silent duplicate found by audit & Public, re-checkable archive \\
\bottomrule
\end{tabular}
\end{table}

\subsection*{Risks and Open Challenges}
%v5-OLD: \rev{Several of these risks are structural: they cannot be solved by individual diligence, only by venues, institutions, funders, and model providers acting together.}
\rev{Several of \revtwo{the identified risks are structural and need venues, institutions, funders, and model providers to act together.}}

\noindent \textbf{Goodhart's law.} \emph{Challenge:} with a public rubric and known reviewer models, authors can optimize for the score; honesty signals such as stated limitations were rewarded by all reviewers, and are therefore gameable. \emph{Insight:} rotate and partly conceal reviewer configurations, and tie scores to re-executable evidence rather than to prose.

\noindent \textbf{Self-preference.} \emph{Challenge:} same-family judging may inflate scores. \emph{Insight:} require at least one reviewer from a different model family than the generator, and report scores per family.

\noindent \textbf{Self-consistency as validation.} \emph{Challenge:} a simulator built by the same agent that proposes the method can only confirm it. \emph{Insight:} independent ground truth, real traces, and shared testbeds -- the fourth standard of evidence.

\noindent \textbf{Credit.} \emph{Challenge:} when the prompt carries the key insight, authorship becomes ambiguous; AI tools cannot be authors because they cannot take responsibility~\cite{cope2024ai}. \emph{Insight:} verbatim prompt disclosure makes credit assignment possible, and should become standard.

\noindent \textbf{Shadow reviewing and injection.} \emph{Challenge:} undisclosed AI use by reviewers and hidden prompts by authors~\cite{lin2025hidden}. \emph{Insight:} sanctioned tools, sanitized manuscript text before any AI processing, and attestation instead of detection.

%\rev{\emph{Access and cost.} \textbf{Challenge:} audiences of the keynote~\cite{rothenberg2026keynote} raised a question the track did not address: who can afford agentic research? Participants cited reported token budgets of frontier-lab researchers that rival a typical multi-year university grant. Even if such figures are anecdotal, the risk is real: if results depend on token budgets, knowledge production drifts toward those who can pay for frontier models, and a two-tier system emerges between groups and students, inside and across institutions. \textbf{Insight:} institution-wide licenses and shared compute, venue-provided AI tools available equally to all authors, and evaluation of outputs -- quality and verification -- rather than of spend.}

%v5-OLD: \rev{\emph{Access and cost.} \textbf{Challenge:} when agents do the work, results scale with model access and token budgets, not only with ideas and expertise. Knowledge production may drift toward groups and institutions that can pay for frontier models, and students in the same lab may compete on unequal terms. Venues that provide AI review to some authors but not others would amplify the gap. \textbf{Insight:} treat model access as shared research infrastructure -- institution-wide licenses and pooled compute, like libraries and testbeds today; have venues offer the same AI pre-review to every author; and judge contributions by the quality and verification of their outputs, never by the resources spent to produce them.}
\noindent \rev{\textbf{Access and cost.} \emph{Challenge:} when agents do the work, results scale with model access and token budgets, not only with ideas and \revtwo{expertise; knowledge production may drift toward those} that can pay for frontier models. \emph{Insight:} treat model access as shared research \revtwo{infrastructure, like libraries and testbeds; offer the same venue AI tools to every author; and judge contributions by the quality and verification of their outputs, not by the resources spent.}}

\noindent \rev{\textbf{Model dependence.} \emph{Challenge:} reviewer and generator models change or disappear; our archive could not preserve the exact reviewer versions. \emph{Insight:} providers should offer stable, citable model versions and research access; venues should record versions as part of the provenance ledger.}

%v5-OLD: \emph{Skills erosion.} \textbf{Challenge:} doctoral students may learn to manage agents before learning the craft needed to judge ``good \rev{enough'', and pipelines that silently fix errors also remove the mistakes students learn from.} \textbf{Insight:} curricula must keep unaided problem formulation and review as graded skills -- in the same way as children still learn arithmetic before using a calculator.
\noindent \textbf{Skills erosion.} \emph{Challenge:} doctoral students may learn to manage agents before learning the craft needed to judge ``good \rev{enough'', and pipelines that silently fix errors remove the mistakes students learn from.} \emph{Insight:} curricula must keep unaided problem formulation and review as graded skills\revtwo{, the skills AI leaves to humans~\cite{bjornson2026automating}} -- \revtwo{as} children still learn arithmetic before using a calculator.

\section*{Final Thoughts}
%v5-OLD: The CNSM 2026 experiment set out to ask whether humans can leave the research loop. Our answer is that they can leave the keyboard, but not the loop. Within one session, an agent can now turn a well-framed idea into a disciplined, citation-clean paper; an ensemble of LLMs can rank such papers consistently. What neither could do was establish that a claim is true, notice that a rule was broken, or detect that a review was missing. Those tasks fell to humans -- often by accident rather than by design. \jg{The same reason that a human operator cannot be removed from the loop in network management.}
The CNSM 2026 Agentic AI Researcher \revthree{track} set out to ask whether humans can leave the research loop. Our answer is that they can leave the keyboard, but not the loop. Within one session, an agent can now turn a well-framed idea into a disciplined, citation-clean paper; an ensemble of LLMs can rank such papers consistently. What neither could do was establish that a claim is true, notice that a rule was broken, or detect that a review was missing. Those tasks fell to humans -- often by accident rather than by design. \jg{\revtwo{For the same reason, human operators stay in the loop of network management.}}

%v5-OLD: The bottleneck has therefore shifted from writing to evidence, and from reviewing to accountable judgment. \rev{When speed conflicts with validity or with the system's ability to correct itself, speed must give way.} We maintain a cautious, engineering-minded optimism: our community knows how to manage complex systems with ownership, guards, watchdogs, and audits, and the review process deserves the same treatment. \rev{We invite researchers to delegate only what they can verify, venues to run such experiments openly, publish their archives, and make human checks provable, funders to support shared infrastructure for verification, and model providers to keep the models used in research stable and citable -- so that a human decision in research is not only present, but provable.}
The bottleneck has therefore shifted from writing to evidence, and from reviewing to accountable judgment. We maintain a cautious, engineering-minded optimism: our community knows how to manage complex systems with ownership, guards, watchdogs, and audits, and the review process deserves the same treatment. \rev{We invite researchers to delegate only what they can verify, venues to run such experiments \revtwo{openly and publish their archives,} funders to support shared \revtwo{verification infrastructure,} and model providers to keep \revtwo{research models} stable and citable -- so that a human decision in research is not only present, but provable.}

\section*{Acknowledgment}
The authors thank all 22 Research Directors who submitted to the track, and the CNSM 2026 organizers. \rev{We thank A. Teixeira da Silva (UNICAMP), who ran the IRIS experiment and kept its run records. C. E. Rothenberg was supported by the S\~ao Paulo Research Foundation (FAPESP) grants 2021/00199-8 (SMARTNESS) and 2025/16251-0. D. Carrascal and E. Rojas were supported by  project TUCAN6-CM (TEC-2024/COM-460), funded by the Comunidad de Madrid under ORDEN 5696/2024.} \emph{AI-use disclosure:} writing assistance by \revtwo{Anthropic} Claude Opus 5.5, \revtwo{Fable 5.2} and \rev{OpenAI GPT6.2 Sol}; the authors provided the content, verified every number and reference, and take full responsibility for the text. The reviews analyzed here were produced by ChatGPT, Gemini, and Claude as part of the experiment.

\bibliographystyle{IEEEtran}
\bibliography{commag_cnsm_ai_track}

@misc{varga2026archive,
  author       = {P. Varga and J. Gal{\'a}n-Jim{\'e}nez and E. Rojas and D. Carrascal},
  title        = {{CNSM} 2026 -- The Agentic {AI} Researcher: Experiment Archive},
  howpublished = {Zenodo, v1.0.0},
  doi          = {10.5281/zenodo.24038002},
  note         = {Released Nov. 7, 2026},
  year         = {2026}
}

@misc{varga2026repo,
  author       = {P. Varga and J. Gal{\'a}n-Jim{\'e}nez and E. Rojas and D. Carrascal},
  title        = {{NETSERV-UAH/cnsm-2026-cfaip}: {CNSM} 2026 -- The Agentic {AI} Researcher Experiment Archive},
  howpublished = {GitHub repository, release v1.0.0},
  doi          = {10.5281/zenodo.24038002},
  note         = {Available: \url{https://github.com/NETSERV-UAH/cnsm-2026-cfaip}, Accessed on: {Nov.} 29, 2026},
  year         = {2026}
}

@misc{rothenberg2026keynote,
  author       = {C. E. Rothenberg},
  title        = {Agentic {AI} Researcher: Initial Experiences and Outlook},
  howpublished = {Keynote, CNSM 2026, Zenodo},
  doi          = {10.5281/zenodo.23689515},
  note         = {{Oct.} 27, 2026},
  year         = {2026}
}

@article{bjornson2026automating,
  author  = {E. Bj{\"o}rnson and M. Dohler and J. Hoydis and R. W. Heath, Jr.},
  title   = {Automating Wireless Research and Development: What Remains Human?},
  journal = {IEEE Commun. Mag.},
  note    = {early access},
  doi     = {10.1109/MCOM.001.2600273},
  year    = {2026}
}

@article{ameur2026eurocomply,
  author  = {M. Ameur and B. Brik and A. Ksentini},
  title   = {{EUROCOMPLY}: Enabling Zero-Touch {AI} Compliance Auditing via {LLM}-Based Agentic {AI}},
  journal = {IEEE Commun. Mag.},
  volume  = {64},
  number  = {7},
  pages   = {82--88},
  month   = jul,
  doi     = {10.1109/MCOM.001.2500366},
  year    = {2026}
}

@misc{yamada2025aiscientistv2,
  author       = {Y. Yamada and R. T. Lange and C. Lu and S. Hu and C. Lu and J. Foerster and J. Clune and D. Ha},
  title        = {The {AI} Scientist-v2: Workshop-Level Automated Scientific Discovery via Agentic Tree Search},
  howpublished = {arXiv:2504.08066},
  month        = apr,
  year         = {2025}
}

@misc{bianchi2025agents4science,
  author       = {F. Bianchi and O. Queen and N. Thakkar and E. Sun and J. Zou},
  title        = {Exploring the Use of {AI} Authors and Reviewers at {Agents4Science}},
  howpublished = {arXiv:2511.15534},
  month        = nov,
  year         = {2025}
}

@inproceedings{panickssery2024selfpref,
  author    = {A. Panickssery and S. R. Bowman and S. Feng},
  title     = {{LLM} Evaluators Recognize and Favor Their Own Generations},
  booktitle = {Advances in Neural Information Processing Systems 37 (NeurIPS 2024)},
  year      = {2024}
}

@inproceedings{liang2024monitoring,
  author    = {W. Liang and Z. Izzo and Y. Zhang and H. Lepp and H. Cao and X. Zhao and L. Chen and H. Ye and S. Liu and Z. Huang and D. McFarland and J. Y. Zou},
  title     = {Monitoring {AI}-Modified Content at Scale: A Case Study on the Impact of {ChatGPT} on {AI} Conference Peer Reviews},
  booktitle = {Proc. 41st Int'l. Conf. Machine Learning (ICML), PMLR vol. 235},
  pages     = {29575--29620},
  year      = {2024}
}

@misc{biswas2026aaai,
  author       = {J. Biswas and others},
  title        = {{AI}-Assisted Peer Review at Scale: The {AAAI}-26 {AI} Review Pilot},
  howpublished = {arXiv:2604.13940},
  month        = apr,
  year         = {2026}
}

@misc{lin2025hidden,
  author       = {Z. Lin},
  title        = {Hidden Prompts in Manuscripts Exploit {AI}-Assisted Peer Review},
  howpublished = {arXiv:2507.06185},
  month        = jul,
  year         = {2025}
}

@misc{cope2024ai,
  author       = {{Committee on Publication Ethics (COPE)}},
  title        = {Authorship and {AI} Tools -- {COPE} Position Statement},
  note         = {Available: \url{https://publicationethics.org/guidance/cope-position/authorship-and-ai-tools}, Accessed on: Nov. 29, 2026},
  year         = {2024}
}

@misc{cui2026llmnm,
  author       = {Y. Cui and M. Xing and L. Zhang},
  title        = {A Framework for {LLM} Agent-Assisted Network Management with Human-in-the-Loop},
  howpublished = {IETF Internet-Draft draft-cui-nmrg-llm-nm-02, work in progress},
  month        = jul,
  year         = {2026}
}

@misc{ahmad2026society,
  author       = {R. Ahmad and others},
  title        = {A Society of {AI} Scientists},
  howpublished = {alphaXiv preprint},
  note         = {Available: \url{https://www.alphaxiv.org/abs/2611.society-ai-scientists}, Accessed on: Nov. 29, 2026},
  month        = nov,
  year         = {2026}
}

@misc{verona2026,
  author       = {I. Weber and M.-O. Pahl and J. Witte and others},
  title        = {Verona Declaration on the Use of Generative {AI} in Computing Research, Version 1.0},
  howpublished = {Zenodo},
  doi          = {10.5281/zenodo.24120769},
  note         = {Available: \url{https://veronadeclaration.org/}, Accessed on: Dec. 1, 2026},
  month        = nov,
  year         = {2026}
}

\begin{IEEEbiographynophoto}{Pal Varga}
is the head of the Department of Telecommunications and Artificial Intelligence at the Budapest University of Technology and Economics, Hungary. His research focuses on network and service management, Industrial IoT, Cyber-Physical Systems of Systems, and agentic AI. He is Associate Editor for IEEE TNSM and the IET Cyber-Physical Systems: Theory and Applications. He is the Editor-in-Chief of the Infocommunications Journal. He is the co-founder of the Generative AI in Network Management (GAIN) workshop series\revthree{, served as Keynote Co-Chair of CNSM 2026, and initiated its Agentic AI Researcher track}.
\end{IEEEbiographynophoto}

\begin{IEEEbiographynophoto}{David Carrascal}
is an Assistant Professor at the Universidad de Alcal\'a (UAH), Spain, and a member of the NetIS research group. He received his Ph.D. in Information and Communication Technologies from UAH in 2025, cum laude and with International Mention. His research focuses on programmable and softwarized networks, in-band control architectures, AI-driven network and resource management, Industrial IoT, and the cloud-edge continuum. He has contributed to several competitive research projects and NextGenerationEU-funded R\&D initiatives on 5G/6G networks. He served as Web Chair and \revthree{Local Arrangements Chair} at CNSM 2026, and \revthree{as} Publicity and Social Media Chair of the BORDE workshop at IFIP Networking 2026.
\end{IEEEbiographynophoto}

\begin{IEEEbiographynophoto}{Jaime Gal\'an-Jim\'enez}
(Senior Member, IEEE) is an Associate Professor at the University of Extremadura, Spain, where he \revthree{has also served} as Deputy Vice-Rector of Digital Transformation since 2024. His main research interests are network management, carbon-aware routing, AI/ML applied to networking, Non-Terrestrial Networks, and softwarized and programmable networks. He is an Editor of IEEE Transactions on Network and Service Management, IEEE Transactions on Green Communications and Networking, IEEE Transactions on Mobile Computing, Journal of Network and Systems Management, Computer Networks and Ad Hoc Networks. He was General \revthree{Co-Chair} at CNSM 2026.
\end{IEEEbiographynophoto}

\begin{IEEEbiographynophoto}{Elisa Rojas} is an Associate Professor at Universidad de Alcal\'a (UAH)\revthree{, Spain}. Previously, she was a postdoctoral researcher at IMDEA Networks, CTO at Telcaria Ideas S.L., and a Master's lecturer on NFV and SDN at Carlos III University of Madrid (UC3M). Her research focuses on SDN/NFV, Ethernet routing, IoT/LLNs, and edge-cloud computing architectures. She has held visiting positions at the University of Cambridge, NEC Labs, Fujitsu Labs, FBK CREATE-NET, and Osaka University. She currently serves as Associate Editor for Elsevier Computer Networks. \revthree{She was General Co-Chair} at CNSM 2026.
\end{IEEEbiographynophoto}

\begin{IEEEbiographynophoto}{Christian Esteve Rothenberg}
%v5-OLD: \rev{is an Associate Professor at the School of Electrical and Computer Engineering (FEEC) of the University of Campinas (UNICAMP), Brazil, where he leads the INTRIG research group. He is the Director and Principal Investigator of SMARTNESS 2030, a FAPESP Engineering Research Center with academic and industry partners. His research covers programmable and softwarized networks, network and service management, and the use of AI agents in networking research and operations. He was Research Director of the IRIS work accepted work and gave the keynote of the CNSM 2026 Agentic AI Researcher track. \todo{CER: check and add IEEE grade, editorial roles}}
is an Associate Professor at the School of Electrical and Computer Engineering (FEEC) of the University of Campinas (UNICAMP), Brazil, where he leads the INTRIG research group. He is the Director and Principal Investigator of SMARTNESS 2030, a FAPESP Engineering Research Center with academic and industry partners. His research covers programmable and softwarized networks, network and service management, and the use of AI agents in networking research and operations. He was \revtwo{a Research Director of the accepted IRIS submission} and gave the keynote of the CNSM 2026 Agentic AI Researcher track.
\end{IEEEbiographynophoto}

\end{document}